\documentclass[superscriptaddress,12pt,onecolumn,nofootinbib]{revtex4-2} 

\usepackage{mathtools}
\usepackage{braket}
\usepackage{hyperref}

\usepackage{booktabs,makecell,array}
\newcolumntype{P}[1]{>{\raggedright\arraybackslash}p{#1}}

\usepackage{amsmath}  
\usepackage{amsfonts} 
\usepackage{graphicx} 
\usepackage{esvect}
\usepackage{mathtools}

\usepackage{xcolor}
\usepackage{appendix}
\usepackage{siunitx} 
\usepackage{mathrsfs}

\usepackage{placeins}

\newcounter{researchquestion}

\usepackage[caption=false]{subfig} 

\usepackage{pbox}

\usepackage{mathtools}
\makeatletter
\newcommand{\vast}{\bBigg@{3}}
\newcommand{\Vast}{\bBigg@{3.5}}
\makeatother

\begin{document}


\title{Every Irreducible Polarized IKKT Vacuum is a Fuzzy Sphere}




\author{Trung V. Phan}
\email{{tphan@natsci.claremont.edu}}
\affiliation{Department of Natural Sciences, Scripps and Pitzer Colleges, \\ Claremont Colleges Consortium, Claremont, CA 91711, USA}

\begin{abstract}
In this brief note, we show that the fuzzy sphere solutions exhaust all nontrivial local minima of the classical bosonic action of the polarized IKKT matrix model. Consequently, all classical vacua preserve $16$ supersymmetries and are classified, up to unitary equivalence, by integer partitions of the matrix dimension. Our result completes the matrix-side vacuum classification used in the correspondence with supersymmetric solutions of Euclidean type IIB supergravity.
\end{abstract}

\date{\today}

\maketitle 

\section{Introduction}

The classical bosonic equations of motion of the polarized IKKT matrix model require the seven transverse matrices to vanish, while the remaining three matrices, $\{\hat{X}_a\}^3_{a=1}$, satisfy the following coupled matrix equations \cite{hartnoll2025polarised}:
\begin{equation}
    \sum_{b=1}^3 \left[\hat{X}_b,[\hat{X}_b,\hat{X}_a]\right]
    + \frac{3\Omega^2}{32}\hat{X}_a
    + i\frac{\Omega}{2}\sum_{b,c=1}^3
    \varepsilon_{abc}[\hat{X}_b,\hat{X}_c]
    = 0 \ ,
    \label{eq:EoM}
\end{equation}
where $\hat{X}_a$ are traceless Hermitian $N\times N$ matrices with the matrix dimension $N\geq 2$. The parameter $\Omega > 0$ sets the mass scale of the SUSY-preserving deformation. The corresponding reduced classical bosonic action is:
\begin{equation}
    S \left(\{\hat{X}_a\}^3_{a=1} \right) = \text{Tr} \left\{
    -\frac{1}{4}\sum_{a,b=1}^3
    [\hat{X}_a,\hat{X}_b]^2
    + \frac{3\Omega^2}{64}\sum_{a=1}^3 \hat{X}_a^2
    + i\Omega \hat{X}_1[\hat{X}_2,\hat{X}_3]
    \right\} \ .
    \label{eq:action}
\end{equation}
Although Eq. \eqref{eq:EoM} (as well as similar systems of matrix equations) can be solved numerically to obtain irreducible representations using e.g. the approach developed in \cite{murray2026numerical}, our focus here is on finding analytical solutions. Throughout this work, we only consider classical bosonic vacua, with the fermionic matrices set to zero. Integrating out the fermions introduces a matrix-dependent Pfaffian and modifies the saddle-point equations.

By multiplying Eq. \eqref{eq:EoM} by $\hat{X}_a$, then summing over $a$, and taking the trace, we can obtained the factorized identity:
\begin{equation}
    \sum_{a,b=1}^3 \text{Tr} \left\{
    \left(
    [\hat{X}_a,\hat{X}_b]
    - i\frac{\Omega}{8}
    \sum_{c=1}^3 \varepsilon_{abc}\hat{X}_c
    \right)
    \left(
    [\hat{X}_a,\hat{X}_b]
    - i\frac{3\Omega}{8}
    \sum_{d=1}^3 \varepsilon_{abd}\hat{X}_d
    \right)
    \right\} = 0 \ .
    \label{eq:HL}
\end{equation}
Setting either factor to zero reveals two families of
stationary solutions satisfying
\begin{equation}
    [\hat{X}_a,\hat{X}_b]
    = i\alpha_* \sum_{c=1}^3
    \varepsilon_{abc}\hat{X}_c \ ,
    \
    \alpha_* \in \left\{
    \frac{\Omega}{8},\frac{3\Omega}{8}
    \right\} \ .
    \label{eq:2sols}
\end{equation}
For either value of $\alpha_*$, the rescaled matrices $\hat{X}_a/\alpha_*$ form a representation of the SU($2$) Lie algebra, thus each nontrivial irreducible block of a solution of Eq. \eqref{eq:2sols} describes a fuzzy sphere \cite{madore1992fuzzy}.
These families, however, differ in their stability properties. To see this,
consider a uniform rescaling $\hat{X}_a= \alpha \hat{J}_a$, with $\alpha \in \mathbb{R}$, for a
fixed nontrivial SU($2$) representation
$\{\hat{J}_1,\hat{J}_2,\hat{J}_3\}$. Along this variation, the bosonic action in
Eq. \eqref{eq:action} further reduces to:
$$
    S(\alpha)=
    \left(
    \frac{\alpha^4}{2}
    -\frac{\Omega \alpha^3}{3}
    +\frac{3\Omega^2\alpha^2}{64}
    \right)
    \sum_{a=1}^3\text{Tr}(\hat{J}_a^2) \ , $$
whose second derivative can be calculated to be:
\begin{equation*}
    \begin{split}
        &\frac{d^2}{d\alpha^2} S(\alpha) \Big|_{\alpha=\Omega/8} = -\frac{\Omega^2}{16} \sum_{a=1}^3 \text{Tr}(\hat{J}_a^2) <0 \ ,
        \\
     &\frac{d^2}{d \alpha ^2} S(\alpha)\Big|_{\alpha=3\Omega/8} = \frac{3\Omega^2}{16} \sum_{a=1}^3\text{Tr}(\hat{J}_a^2) >0 \ .
    \end{split}
\end{equation*}
Thus, the former family is unstable, whereas the latter is
stable (at least, under uniform rescaling) and therefore remains a
candidate for a local minimum of the bosonic action. Since
the bosonic action enters the Euclidean partition function
through the exponential weight $\exp(-S)$, identifying its
minima is of particular interest in determining the dominant
configurations in the semiclassical limit. Furthermore, the minima solutions, i.e. Eq. \eqref{eq:2sols} with $\alpha_*=3\Omega/8$:
\begin{equation}
    [\hat{X}_a,\hat{X}_b]
    = i\frac{3\Omega}{8} \sum_{c=1}^3
    \varepsilon_{abc}\hat{X}_c \ ,
    \label{eq:sphere}
\end{equation}
preserve all $16$ supersymmetries of the polarized IKKT model
and are classified, up to unitary equivalence, by integer
partitions of $N$. These solutions are in
one-to-one correspondence with a family of supersymmetric
solutions of Euclidean type IIB supergravity, where the
dimensions and multiplicities of the irreducible SU($2$)
representations determine the quantized fluxes of the dual
geometries \cite{komatsu2025einsteinp1,komatsu2025einsteinp2}.

However, the vanishing trace sum of matrix products in Eq. \eqref{eq:HL} does not imply that either matrix factor must be zero
as in Eq. \eqref{eq:2sols}. It therefore remains unclear
whether the fuzzy sphere solutions of Eq. \eqref{eq:sphere} exhaust all nontrivial
local minima \cite{hartnoll2025polarised}, leaving open the
question of completeness of the matrix-side vacuum
classification underlying the correspondence. Here, we prove that, for arbitrary finite $N$,
every such minimum satisfies
Eq. \eqref{eq:sphere}. We do so by
explicitly constructing a direction of negative curvature at
every stationary configuration that violates these commutation
relations. Our proof requires no prior assumptions concerning
the symmetry, geometry, or irreducibility of the matrix
configurations. It then follows that every irreducible
classical vacuum of the polarized IKKT model must be a fuzzy sphere.

\section{A necessary condition for a local minimum}

Consider a perturbation of a stationary solution $\{ \hat{X}_a \}^3_{a=1}$ of Eq. \eqref{eq:EoM}:
\begin{equation}
    \hat{X}_a(\beta)=\hat{X}_a+\beta \hat{Y}_a \ ,
    \label{eq:perturbation}
\end{equation}
where $\beta \in \mathbb{R}$ is real-value and $\hat{Y}_a$ are fixed traceless Hermitian
matrices. Along this perturbation, by stationary, the bosonic action $S(\beta)$ must satisfies:
$$ \frac{d}{d\beta} S(0)=0 \ . $$
At a local minimum, every choice of $\hat{Y}_a$ must also satisfy:
\begin{equation}
    \frac{d^2}{d\beta^2}S(0)\geq 0 \ .
    \label{eq:min_cond}
\end{equation} 

Since the action Eq. \eqref{eq:action} is invariant under simultaneous
unitary conjugation of all matrix degrees of freedom, i.e. $\hat{X}_a \rightarrow \hat{U}^\dagger \hat{X}_a \hat{U}$ where $\hat U$ is a unitary matrix, we can always choose a basis
for the perturbed configuration such that the
perturbations satisfy the background gauge condition
\cite{komatsu2025einsteinp2}:
\begin{equation}
    \sum_{a=1}^3[\hat{X}_a,\hat{Y}_a]=0 \ .
    \label{eq:condition}
\end{equation}
In this basis, we show in Appendix \ref{app:variation} that:
\begin{equation}
    \begin{split}
    \frac{d^2}{d\beta^2}S(0)
    &=2\sum_{a=1}^3\text{Tr}\left\{
    \left(-i\sum_{b,c=1}^3\varepsilon_{abc}
    [\hat{X}_b,\hat{Y}_c]-\frac{\Omega}{4}\hat{Y}_a\right)^2
    \right\}\\
    &\ \ \ \ \ \
    -\sum_{a,b=1}^3\text{Tr}\left\{
    \left(i[\hat{X}_a,\hat{Y}_b]\right)^2\right\}
    -\frac{\Omega^2}{32}\sum_{a=1}^3
    \text{Tr}(\hat{Y}_a^2) \ .
    \end{split}
    \label{eq:second}
\end{equation}
Since each matrix being squared is Hermitian, its square is positive semidefinite. Therefore, each trace in the above expression is real and nonnegative.

Define the residual matrices:
$$\hat{R}_a \equiv -\frac{i}{2}\sum_{b,c=1}^3
    \varepsilon_{abc}[\hat{X}_b,\hat{X}_c]
    -\frac{3\Omega}{8}\hat{X}_a \ ,
    \label{eq:R}
$$
hence each $\hat{R}_a$ is traceless and Hermitian. Using these matrices, Eq. \eqref{eq:EoM} can be rewritten as:
\begin{equation}
    -i\sum_{b,c=1}^3\varepsilon_{abc}
    [\hat{X}_b,\hat{R}_c]-\frac{\Omega}{4}\hat{R}_a=0 \ .
    \label{eq:EoMR}
\end{equation}
By the Jacobi identity, $\sum_{a=1}^3[\hat{X}_a,\hat{R}_a]=0$.
Hence $\hat{Y}_a=\hat{R}_a$ satisfies Eq. \eqref{eq:condition}. Since
Eq. \eqref{eq:EoMR} then makes the first term in
Eq. \eqref{eq:second} vanish, we are left with:
$$
    \frac{d^2}{d\beta^2}S(0)=
    -\sum_{a,b=1}^3\text{Tr}\left\{
    \left(i[\hat{X}_a,\hat{R}_b]\right)^2\right\}
    -\frac{\Omega^2}{32}\sum_{a=1}^3
    \text{Tr}(\hat{R}_a^2) \leq 0 \ .
$$
If any residual matrix $\hat{R}_a$ is nonzero, this curvature is negative and therefore the local minimum condition Eq. \eqref{eq:min_cond} fails. Thus every local minimum must satisfies
$\hat{R}_1=\hat{R}_2=\hat{R}_3=0$, or equivalently, Eq. \eqref{eq:sphere}.

\section{Stability of the fuzzy sphere solutions}

We can further show that every solution of Eq. \eqref{eq:sphere}
is a local minimum. By the argument above for simultaneous unitary conjugation, it suffices to consider perturbations satisfying the background gauge condition Eq. \eqref{eq:condition}. For these perturbations, we
show in Appendix \ref{hello} that Eq. \eqref{eq:sphere} implies
\begin{equation}
    \frac{d^2}{d\beta^2}S(0)
    =\frac{2}{3}\sum_{a=1}^3\text{Tr}\left\{
    \left(-i\sum_{b,c=1}^3\varepsilon_{abc}
    [\hat{X}_b,\hat{Y}_c]-\frac{3\Omega}{8}\hat{Y}_a\right)^2
    \right\} +\frac{1}{3}\sum_{a,b=1}^3\text{Tr}\left\{
    \left(i[\hat{X}_a,\hat{Y}_b]\right)^2\right\} \ ,
    \label{eq:positive}
\end{equation}
where both terms are nonnegative. The first term alone is bounded below by
$$(3\Omega^2/32)\sum_{a=1}^3\text{Tr}(\hat Y_a^2)$$ 
for every $N$ and every
representation (see Appendix \ref{hello}). This proves strict local minimality up to unitary
equivalence, even when perturbations mix different irreducible blocks.

\section{Discussion \& Conclusion}

We have found that Eq. \eqref{eq:sphere} is both necessary and sufficient for
a local minimum of the classical bosonic action. At each minimum,
the rescaled matrices $\hat{X}_a/(3\Omega/8)$ form a
representation of SU($2$). The dimensions $n_1,n_2,...,n_k$
of its irreducible blocks give a partition $N=\sum_{j=1}^k n_j$.
Conversely, each partition specifies one minimum (up to unitary
equivalence). On the $j$-th irreducible block, the Casimir constraint is:
$$ \sum_{a=1}^3\hat{X}_a^2=\frac{9\Omega^2}{256}(n_j^2-1)\hat{I}_{n_j \times n_j} \ , $$
where $\hat{I}_{n_j \times n_j}$ is the $n_j \times n_j$ identity matrix. Thus every irreducible classical vacuum of dimension $n_j>1$ of the polarized IKKT model is a fuzzy sphere of radius $\displaystyle \frac{3\Omega}{16} \sqrt{n_j^2-1}$. Any $n_j=1$-dimensional block is trivial

\section{Acknowledgement}

This research was supported by internal funding from the Department of Natural Sciences at Scripps and Pitzer Colleges. We thank Truong H. Cai for the Lean formalization.

\textbf{Formal Verification:}
We formally verified in Lean 4 that Eq. \eqref{eq:sphere}
is both necessary and sufficient for a configuration to be a
local minimum of the reduced action in Eq. \eqref{eq:action}.
The complete formal proofs are provided in the \texttt{anc/}
directory of the arXiv source. To reproduce the verification,
run \texttt{lake exe cache get} followed by \texttt{lake build}
in that directory.

\textbf{AI Transparency Statement:} OpenAI GPT-6 models assisted with initial drafting, language polishing, literature search, and manuscript preparation. The ideas, claims, and framing are the author's. The author assumes responsibility for all content.

\bibliography{main}
\bibliographystyle{apsrev4-2}

\appendix 

\section{Derivation of Eq. \eqref{eq:second} \label{app:variation}}

For the perturbation in Eq. \eqref{eq:perturbation}, define
\begin{equation}
    \hat{Z}_a \equiv -i\sum_{b,c=1}^3
    \varepsilon_{abc}[\hat{X}_b,\hat{Y}_c] \ .
    \label{eq:Z}
\end{equation}
The commutator of two perturbed matrices following Eq. \eqref{eq:perturbation} is
\begin{equation}
    [\hat{X}_a(\beta),\hat{X}_b(\beta)]
    =[\hat{X}_a,\hat{X}_b]
    +i\beta\sum_{c=1}^3\varepsilon_{abc}\hat{Z}_c
    +\beta^2[\hat{Y}_a,\hat{Y}_b] \ .
    \label{eq:expand}
\end{equation}
Squaring Eq. \eqref{eq:expand}, then taking the trace, and collecting
the terms proportional to $\beta^2$ gives the contribution of the
quartic term to $\displaystyle \frac{d^2}{d\beta^2}S(0)$:
\begin{equation}
    \sum_{a=1}^3\text{Tr}(\hat{Z}_a^2)
    -\sum_{a,b=1}^3\text{Tr}\left\{
    [\hat{X}_a,\hat{X}_b][\hat{Y}_a,\hat{Y}_b]\right\} \ .
    \label{eq:quartic}
\end{equation}
The cubic term contributes
\begin{equation}
2i\Omega\,\text{Tr}\left(
    \hat{X}_1[\hat{Y}_2,\hat{Y}_3]
    +\hat{X}_2[\hat{Y}_3,\hat{Y}_1]
    +\hat{X}_3[\hat{Y}_1,\hat{Y}_2]\right) = -\Omega\sum_{a=1}^3\text{Tr}(\hat{Y}_a\hat{Z}_a) \ ,
    \label{eq:cubic}
\end{equation}
where we used cyclicity of the trace. Adding the contribution of the
quadratic term gives:
\begin{equation}
    \frac{d^2}{d\beta^2}S(0)
    = \sum_{a=1}^3\text{Tr}\left(
    \hat{Z}_a^2-\Omega\hat{Y}_a\hat{Z}_a
    +\frac{3\Omega^2}{32}\hat{Y}_a^2\right)
    -\sum_{a,b=1}^3\text{Tr}\left\{
    [\hat{X}_a,\hat{X}_b][\hat{Y}_a,\hat{Y}_b]\right\} \ .
    \label{eq:general}
\end{equation}

Use the background gauge condition Eq. \eqref{eq:condition}, we can rewrite Eq. \eqref{eq:Z} as:
\begin{equation}
    \sum_{a=1}^3\text{Tr}(\hat{Z}_a^2)
    =\sum_{a,b=1}^3\text{Tr}\left\{
    \left(i[\hat{X}_a,\hat{Y}_b]\right)^2\right\} +\sum_{a,b=1}^3\text{Tr}\left\{
    [\hat{X}_a,\hat{Y}_b][\hat{X}_b,\hat{Y}_a]\right\} \ .
    \label{eq:Zsquare}
\end{equation}
To simplify the last term, use the Jacobi identity, i.e.
$$
    [\hat{Y}_b,[\hat{X}_b,\hat{Y}_a]]
    =[[\hat{Y}_b,\hat{X}_b],\hat{Y}_a]
    -[\hat{X}_b,[\hat{Y}_a,\hat{Y}_b]] \ , $$
then first term on the right of Eq. \eqref{eq:Zsquare} vanishes upon summing over $b$ by
Eq. \eqref{eq:condition}. Cyclicity of the trace then gives:
\begin{equation}
    \begin{aligned}
    &\sum_{a,b=1}^3\text{Tr}\left\{
    [\hat{X}_a,\hat{Y}_b][\hat{X}_b,\hat{Y}_a]\right\}
    =\sum_{a,b=1}^3\text{Tr}\left\{
    \hat{X}_a[\hat{Y}_b,[\hat{X}_b,\hat{Y}_a]]\right\}\\
    & \ \ \ \ \ \ =-\sum_{a,b=1}^3\text{Tr}\left\{
    \hat{X}_a[\hat{X}_b,[\hat{Y}_a,\hat{Y}_b]]\right\}
    =-\sum_{a,b=1}^3\text{Tr}\left\{
    [\hat{X}_a,\hat{X}_b][\hat{Y}_a,\hat{Y}_b]\right\} \ .
    \end{aligned}
    \label{eq:mixed}
\end{equation}
Combining Eq. \eqref{eq:Zsquare} and Eq. \eqref{eq:mixed} yields
\begin{equation}
    -\sum_{a,b=1}^3\text{Tr}\left\{
    [\hat{X}_a,\hat{X}_b][\hat{Y}_a,\hat{Y}_b]\right\} =\sum_{a=1}^3\text{Tr}(\hat{Z}_a^2)
    -\sum_{a,b=1}^3\text{Tr}\left\{
    \left(i[\hat{X}_a,\hat{Y}_b]\right)^2\right\} \ .
    \label{eq:key}
\end{equation}
Substituting Eq. \eqref{eq:key} into Eq. \eqref{eq:general} gives
$$
    \frac{d^2}{d\beta^2}S(0) =\sum_{a=1}^3\text{Tr}\left(
    2\hat{Z}_a^2-\Omega\hat{Y}_a\hat{Z}_a+
    \frac{3\Omega^2}{32}\hat{Y}_a^2\right) 
    -\sum_{a,b=1}^3\text{Tr}\left\{
    \left(i[\hat{X}_a,\hat{Y}_b]\right)^2\right\} \ .
$$
The first term in this equation can be rewriten as:
\begin{equation*}
    \text{Tr}\left(2\hat{Z}_a^2
    -\Omega\hat{Y}_a\hat{Z}_a+\frac{3\Omega^2}{32}\hat{Y}_a^2\right) =2\text{Tr}\left\{\left(\hat{Z}_a
    -\frac{\Omega}{4}\hat{Y}_a\right)^2\right\}
    -\frac{\Omega^2}{32}\text{Tr}(\hat{Y}_a^2) \ ,
\end{equation*}
which allows us to arrive at Eq. \eqref{eq:second}.

\section{Derivation of Eq. \eqref{eq:positive} \label{hello}}

Suppose that Eq. \eqref{eq:sphere} holds. Substituting the fuzzy
sphere commutation relations into the left-hand side of
Eq. \eqref{eq:key} then use the definition Eq. \eqref{eq:Z} gives
\begin{equation}
    -\sum_{a,b=1}^3\text{Tr}\left\{
    [\hat{X}_a,\hat{X}_b][\hat{Y}_a,\hat{Y}_b]\right\} 
    =-i\frac{3\Omega}{8}\sum_{a,b,c=1}^3\varepsilon_{abc}
    \text{Tr}\left\{\hat{X}_c[\hat{Y}_a,\hat{Y}_b]\right\}
    =\frac{3\Omega}{8}\sum_{a=1}^3
    \text{Tr}(\hat{Y}_a\hat{Z}_a) \ .
    \label{eq:atSphere}
\end{equation}
Eq. \eqref{eq:general} can be factorized as:
\begin{equation*}
    \frac{d^2}{d\beta^2}S(0)=\sum_{a=1}^3\text{Tr}\left\{
    \left(\hat{Z}_a-\frac{\Omega}{4}\hat{Y}_a\right)
    \left(\hat{Z}_a-\frac{3\Omega}{8}\hat{Y}_a\right)
    \right\} \ .
    \label{eq:factoredsecond}
\end{equation*}
To determine its sign, write the first factor as:
\begin{equation*}
    \hat{Z}_a-\frac{\Omega}{4}\hat{Y}_a
    =\frac{2}{3}\left(\hat{Z}_a-\frac{3\Omega}{8}\hat{Y}_a\right)
    +\frac{1}{3}\hat{Z}_a \ .
\end{equation*}
The first term gives the first square in Eq. \eqref{eq:positive}.
For the second term, Eq. \eqref{eq:key} and Eq. \eqref{eq:atSphere}
give:
\begin{equation}
    \sum_{a=1}^3\text{Tr}\left\{
    \hat{Z}_a\left(\hat{Z}_a-\frac{3\Omega}{8}\hat{Y}_a\right)
    \right\}
    =\sum_{a,b=1}^3\text{Tr}\left\{
    \left(i[\hat{X}_a,\hat{Y}_b]\right)^2\right\} \ .
    \label{eq:B4}
\end{equation}
Together these two terms yield Eq. \eqref{eq:positive}.

To bound the first term in Eq. \eqref{eq:positive}, we expand the square and use
Eq. \eqref{eq:B4} to eliminate the mixed term. Equation \eqref{eq:Zsquare} then gives
$$
    \frac23\sum_{a=1}^3\text{Tr}\left\{
      \left(\hat Z_a-\frac{3\Omega}{8}\hat Y_a\right)^2\right\}
    =\frac{3\Omega^2}{32}\sum_{a=1}^3\text{Tr}(\hat Y_a^2) +\frac13\sum_{a,b=1}^3 \text{Tr}\left\{
       \left(i[\hat X_a,\hat Y_b]+i[\hat X_b,\hat Y_a]\right)^2\right\} \ .
$$
The last term is nonnegative since each matrix being squared is Hermitian.

\end{document}